\documentclass[reprint,superscriptaddress,amsmath,amssymb,aps,floatfix]{revtex4-2}
\usepackage{graphicx}
\usepackage{color}

\usepackage{dcolumn}
\graphicspath{{./Figures/}}
\usepackage{upgreek}
\usepackage{gensymb}
\usepackage{float}
\usepackage{bm}
\usepackage{xcolor}
\usepackage{physics}
\usepackage{longtable}
\usepackage{comment}
\usepackage{upgreek}
\usepackage[normalem]{ulem}

\usepackage{xr}
\makeatletter
\newcommand*{\addFileDependency}[1]{
	\typeout{(#1)}
	\@addtofilelist{#1}
	\IfFileExists{#1}{}{\typeout{No file #1.}}
}
\makeatother

\begin{document}
	
\title{
Exchange-tunable nonreciprocal surface acoustic waves in synthetic antiferromagnets}

\author{Hiroki Matsumoto}
\email[]{matsumoto.hiroki.7y@kyoto-u.ac.jp}
\affiliation{Department of Physics, The University of Tokyo, Hongo, Tokyo 113-0033, Japan}
\affiliation{Institute for Chemical Research, Kyoto University, Uji, Kyoto 611-0011, Japan}

\author{Tomohiro Taniguchi}
\affiliation{National Institute of Advanced Industrial Science and Technology (AIST), Research Institute for Hybrid Functional Integration, Tsukuba, Ibaraki 305-8568, Japan}

\author{Takuya Kawada}
\affiliation{Department of Physics, The University of Tokyo, Hongo, Tokyo 113-0033, Japan}
\affiliation{Department of Basic Science, The University of Tokyo, Bunkyo, Tokyo 113-0033, Japan}

\author{Masashi Kawaguchi}
\affiliation{Department of Physics, The University of Tokyo, Hongo, Tokyo 113-0033, Japan}

\author{Masamitsu Hayashi}
\email[]{hayashi@phys.s.u-tokyo.ac.jp}
\affiliation{Department of Physics, The University of Tokyo, Hongo, Tokyo 113-0033, Japan}
\affiliation{Trans-scale quantum science institute (TSQS), The University of Tokyo, Hongo, Tokyo 113-0033, Japan}

\newif\iffigure
\figurefalse
\figuretrue

\date{\today}

\begin{abstract}
We investigate nonreciprocal surface acoustic wave (SAW) propagation in synthetic antiferromagnets (SAFs) consisting of CoFeB/Ru/CoFeB trilayers, in which the interlayer exchange coupling between the ferromagnetic layers is controlled by the Ru spacer thickness. 
SAW transmission measurements reveal that both the resonance field and linewidth depend on the SAW propagation direction. 
Calculations based on the Landau-Lifshitz-Gilbert (LLG) equations reproduce the directional dependence and show that the asymmetric magnon dispersion arising from interlayer dipolar coupling is enhanced by interlayer exchange coupling. 
Consistent with the calculations, we find that the SAW nonreciprocity becomes more pronounced with increasing interlayer exchange coupling. 
These results clarify the role of interlayer exchange coupling in nonreciprocal SAW propagation in SAFs and demonstrate that the nonreciprocity can be controlled by varying the spacer thickness.
\end{abstract} 

\maketitle

Surface acoustic waves (SAWs) can be electrically excited on a piezoelectric substrate using interdigital transducers (IDTs) patterned on the substrate.
That is, electrical signals applied to the IDTs are converted to elastic waves in the substrate via piezoelectric coupling and vice versa.
If one forms a pair of IDTs separated by a distance smaller than the SAW decay length, which is typically of the order of a millimeter, an elastic wave launched from one IDT can travel the substrate surface and reach the other IDT.
This process can be detected electrically using, for example, a vector network analyzer (VNA).
When a magnetic thin film is formed on the substrate in between the IDT pair, the elastic energy associated with the SAW is absorbed by the film via excitation of spin waves\cite{Weiler2011, Dreher2012}.
The absorption takes a maximum when the spin wave resonance condition is met.
For example, one may apply an external magnetic field to tune the spin wave resonance frequency and match it to the SAW excitation frequency.
Under such circumstance, the SAW transmission exhibits a minimum at a certain magnetic field, which we refer to as the resonance field. 

In general, SAW transmission is reciprocal, that is, the SAW amplitude is the same when the waves travel to the 'right' or to the 'left'.
However, studies have shown that SAW transmission through a magnetic thin film can be nonreciprocal \cite{Shah2020, Kuess2021, Matsumoto2022, Kuess2023, Kuess2023a, Kuess2023b, Hu2024, Kuess2024, Kuess2025}.
With SAW-spin wave coupling, SAW transmission becomes nonreciprocal when the dispersion relation of spin waves is assymetric.
For example, in a heavy-metal/ferromagnet bilayer with Dzaloshinskii-Moriya interaction (DMI) \cite{Dzyaloshinsky1958, Moriya1960}, the associated chiral exchange field breaks the symmetry of the spin wave dispersion \cite{Nembach2015} and induces non-reciprocal transmission of SAW.
The symmetry breaking occurs because the exchange field depends on the sign of the wavenumber (i.e. its propagation direction).
Similarly, dynamic dipolar-dipolar interaction between ferromagnetic layers separated by a non-magnetic layer gives rise to an asymmetric spin wave mode dispersion \cite{Gallardo2019, Ishibashi2020, Shiota2020}.
In both cases, the spin wave resonance condition, e.g. the spin wave resonance field, differs for spin wave modes that travel in opposite direction \cite{Xu2020, Kuess2020}. 

A previous study \cite{Matsumoto2022} used a trilayer structure in which the two ferromagnetic CoFeB layers were coupled antiferromagnetically via interlayer exchange coupling \cite{Parkin1990, Parkin1991}, a film stack referred to as synthetic antiferromagnets (SAFs).
The SAW transmission amplitude showed a significant nonreciprocity, and the degree of nonreciprocity was dependent on the strength of the interlayer exchange coupling.
However, the magnetic field at which the SAW transmission amplitude takes a minimum, i.e. the resonance field, was the same when the SAW propagation was reversed, inconsistent with macrospin-based numerical calculations.
As such, the reason behind the large amplitude nonreciprocity has remained unidentified.
As the previous study suggested that the thick CoFeB layers (thickness was 20 nm each) caused non-uniform magnetization profile along the film normal that can hinder using the macrospin approximation, here we investigate nonreciprocal propagation of SAW in SAFs with 5 nm-thick CoFeB layers.
We find that the spin wave resonance condition is clearly different for waves traveling in opposite directions, indicating asymmetric spin wave dispersion in the system.
The degree of nonreciprocity for the resonance field scales with the strength of interlayer exchange coupling, thus clarifying the role of interlayer exchange coupling on the SAW nonreciprocity.
\begin{figure}[bt]
	\centering
	\includegraphics[scale=0.40]{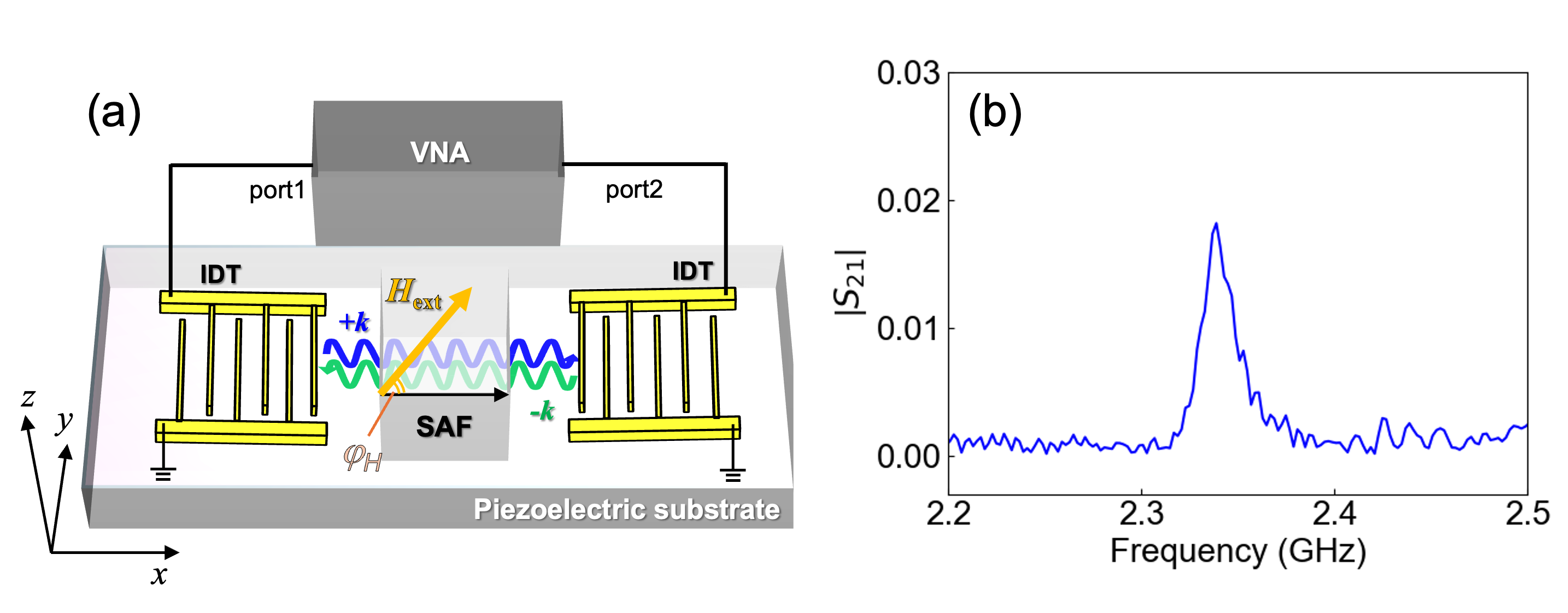}	
	\caption{(a) Schematic illustration of the SAW device and the experimental setup. (b) A representative transmission spectrum ($|S_{21}|$) around the resonance frequency of the 5th harmonic mode of Rayleigh wave.
		\label{fig:setup}
	}
\end{figure}

A schematic of a SAW device and the experimental setup for SAW transmission measurements, including the coordinate axis, are illustrated in Fig.~\ref{fig:setup}(a).
The SAW device has a pair of IDTs on a piezoelectric $Y$+128$^\mathrm{o}$-cut LiNbO$_{3}$ substrate.
The width and pitch of each IDT are 2 $\mu$m and 8 $\mu$m, respectively. 
The SAW device is defined such that SAWs propagate along the crystal-$X$ axis of LiNbO$_{3}$, which coincides with the lab $x$-axis defined in Fig.~\ref{fig:setup}(a).
A magnetic thin film is placed in between the IDT pair.
The IDTs are made of Ta(5)/Cu(50)/Pt(3) and the stacking of the magnetic thin film is Sub./Ta(3)/Ru(3)/CoFeB(5)/Ru($t_\mathrm{Ru}$)/CoFeB(5)/Ru(3)  (units in nanometers).
RF magnetron sputtering and standard optical lithography were used to pattern the film, IDTs and contact electrodes.
The interlayer exchange coupling field $H_\mathrm{E}$, which represents the strength of the antiferromagnetic interlayer exchange coupling of the two CoFeB layers, were estimated using transport measurements \cite{Matsumoto2022}.
The planar Hall effect was exploited to infer the magnetization direction of the two layers.
We find $\mu_{0}H_\mathrm{E} \sim 60.6, 39.9, 21.0, 10.4$ mT for films with $t_\mathrm{Ru} = 0.50, 0.53, 0.56, 0.59$ nm, respectively.
Vector network analyzer (VNA) were used to obtain the scattering matrix of the SAWs.
Elements of the scattering matrix $S_{21}$ and $S_{12}$ provide information on SAW transmission amplitude that propagates along $+x$ and $-x$, respectively.
All measurements are performed at room temperature.

Figure~\ref{fig:setup}(b) shows a representative spectrum of $|S_{21}|$ under an external magnetic field of $\mu_{0}H_\mathrm{ext} \approx$ 110 mT applied along the $y$-axis.
The magnetic field is sufficiently large such that spin wave excitation is suppressed in the frequency range studied.
$|S_{21}|$ shows a peak at around 2.35 GHz, which corresponds to the 5th harmonic of the Rayleigh wave (sound wave velocity of $Y$+128$^\mathrm{o}$-cut LiNbO$_{3}$ is $\approx$ 3.84 km/s \cite{Kawada2021}) and is sufficiently high to excite spin waves in the SAF \cite{Matsumoto2022, Matsumoto2024nanolett}.
The frequency of the VNA is therefore fixed to 2.35 GHz hereafter.
\begin{figure}[bt]
	\begin{minipage}{1\hsize}
		\includegraphics[scale=0.25]{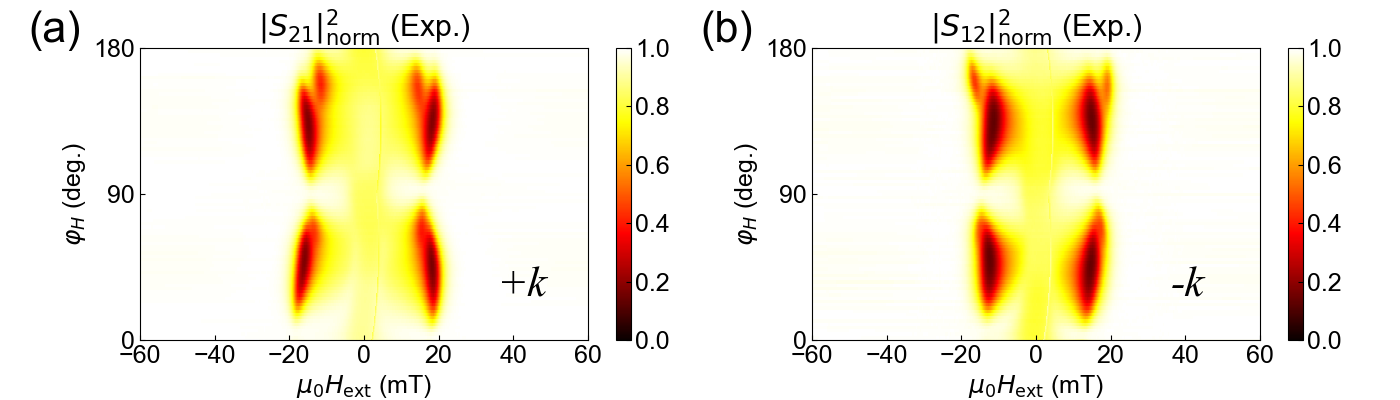}
	\end{minipage}\\
	\begin{minipage}{1\hsize}
		\includegraphics[scale=0.25]{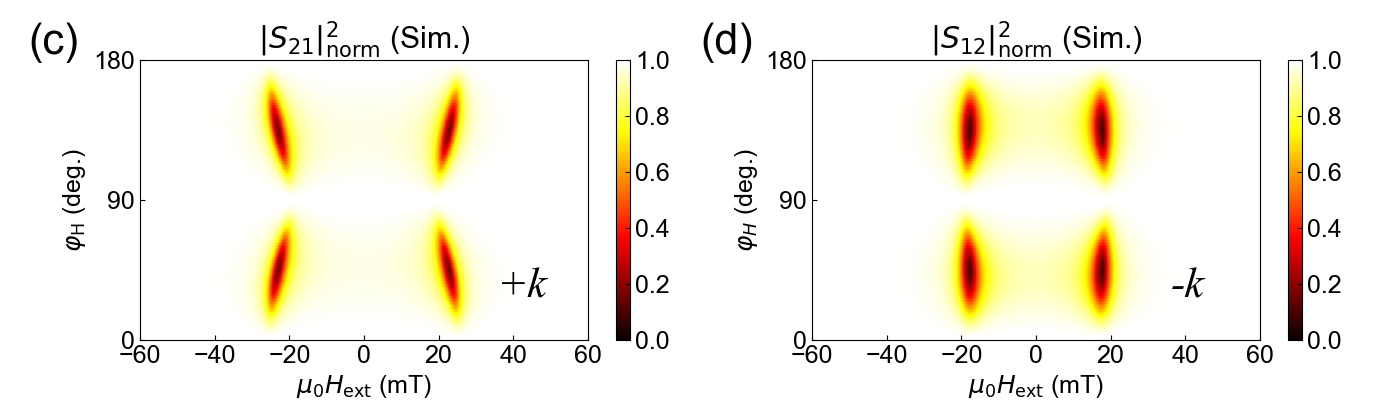}
	\end{minipage}
			
	\caption{(a, b) Normalized $|S_{21}|^{2}$ and $|S_{12}|^{2}$ as a function of the magnitude and orientation of the external magnetic field measured in the device with $t_\mathrm{Ru}$ = 0.50 nm. (c,d) Simulated $|S_{21}|^{2}_\mathrm{norm}$ and $|S_{12}|^{2}_\mathrm{norm}$ as a function of the magnitude and orientation of the external magnetic field calculated under $\mu_{0}H_\mathrm{E}$ = 60.6 mT.
		\label{fig:colorplot}
	}
\end{figure}

The SAW transmission amplitude $S_{21}$($S_{12}$) was measured while an in-plane external magnetic field $H_\mathrm{ext}$ was applied [see Fig.~\ref{fig:setup}(a)].
The relative angle between the magnetic field and the $x$-axis is defined as $\varphi_{H}$.
Figures~\ref{fig:colorplot}(a) and \ref{fig:colorplot}(b) show the contour plots of the normalized $|S_{21}|^{2}$ and $|S_{12}|^{2}$, respectively, against $\mu_{0}H_\mathrm{ext}$ and $\varphi_{H}$ for the device with $t_\mathrm{Ru}=0.50$ nm ($\mu_{0}H_\mathrm{E}$ = 60.6 mT).
Clearly, the transmitted power shows a significant drop at around $\mu_{0} |H_\mathrm{ext}| \sim 10-20$ mT.
The four-fold symmetry of the changes in $|S_{21(12)}|$ with respect to the magnetic field orientation observed here indicates SAW induced excitation of spin waves \cite{Weiler2011, Dreher2012}.
$|S_{21}|$ and $|S_{12}|$, which represent transmission of SAW that traveled along $+x$ and $-x$, respectively, show different magnetic field dependence.

\begin{table}[b]
	\caption{Parameters used in the numerical calculations.}
	\begin{tabular}{cccc}
		\hline
		parameter & notation & value & unit \\
		\hline \hline
		Gyromagnetic ratio & $\gamma/2\pi$ & 28 &  GHz/T \\
		Gilbert damping coefficient & $\alpha$ & 0.01 & no unit \\
		Saturation magnetization & $\mu_{0}M_\mathrm{S}$ & 1.51 & T \\
		Longitudinal strain amplitude & $\varepsilon_{xx, 0}$ & 2 $\times$ 10$^{-6}$ & no unit \\
		Shear strain amplitude & $\varepsilon_{xz, 0}$ &  4$\times$ 10$^{-7}$ & no unit \\
		Transmitted SAW power & $P_{0}$ & 0.75 & \textmu W\\
		\hline \hline
	\end{tabular}	
	\label{table1}
\end{table}

\begin{figure}[t]
	\centering
	\includegraphics[scale=0.45]{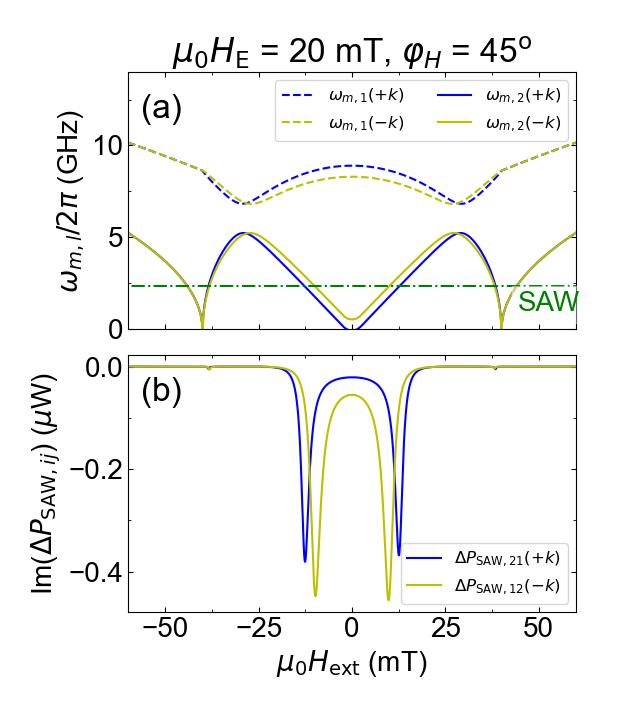}	
	\caption{Simulated results for $\mu_{0}H_\mathrm{E}$ = 20 mT and $\varphi_{H} = 45^\mathrm{o}$. (a) The external magnetic field dependence of resonance angular frequency of magnetization dynamics in SAF $\omega_{m,l}$. $l = 1$ and $l = 2$ corresponds to acoustic and optical modes, respectively. (b) Imaginary part of SAW complex power change as a function of the external magnetic field simulated 2.3 GHz SAW, representing the energy transfer from SAWs to spin waves.
		\label{fig:dispersion}
	}
\end{figure}

We perform numerical calculations of the Landau-Lifshitz-Gilbert (LLG) equation \cite{Landau1935, Gilbert2004} to simulate the nonreciprocal SAW transmission in the SAF.
Details of the calculation are described in the Supplemetary Material (SM)\cite{supp}.
The parameters used in the calculations are shown in Table~\ref{table1}.
First we study the asymmetric spin wave dispersion in the symmetric SAF \cite{Ishibashi2020, Shiota2020, Matsumoto2024nanolett}.  
The calculated $\mu_{0}H_\mathrm{ext}$ dependence of the spin wave eigenfrequency of the in-phase (solid lines, $\omega_{m,1} / 2 \pi$) and anti-phase (dotted lines, $\omega_{m,2} / 2 \pi$) modes are presented Fig.~\ref{fig:dispersion}(a).
The eigenfrequency of the spin wave in-phase mode near zero field is smaller than that of the anti-phase mode.
The two modes anti-cross at $\mu_{0} |H_\mathrm{ext}| \sim$ 30 mT ~\cite{Shiota2020}.
This is consistent with previous studies \cite{Waring2020, Ishibashi2020, Shiota2020, Sud2020} which showed that the resonance frequency of the in-phase mode is lower than that of the anti-phase mode when $|H_\mathrm{ext}| < \sqrt{2}H_\mathrm{E}$.
The eigenfrequencies are symmetric with respect to the sign of the external magnetic field, a characteristic of the symmetric SAF.
The yellow and blue lines show the eigenfrequencies for positive (along $+x$) and negative (along $-x$) wave vectors.
The horizontal green dashed line represents the SAW resonance frequency used in the experiments.
Here we assume that the power absorption due to spin wave excitation takes a maximum when the spin wave eigenfrequency matches the SAW resonance frequency.
(This is indeed the case as we show below.)
As is evident in Fig.~\ref{fig:dispersion}(a), the resonance field, the field at which the SAW resonance frequency equals the spin wave eigenfrequency, is different for the two SAWs moving in opposite directions.
The difference is caused by the interlayer dipolar field, which breaks the inversion symmetry of propagating spin waves \cite{Gallardo2019, Ishibashi2020}.

To calculate the SAW power absorption due to spin wave excitation in the SAF, we follow the formula developed by Refs.~\cite{Weiler2011, Dreher2012}. 
For simplicity, we assume contribution from the magneto-rotation coupling \cite{Xu2020} is negligible.
The square of the SAW transmission amplitude $|S_{ij}|^{2}$ is given by
\begin{equation} 
\label{simulated transmittance}
|S_{ij}|^{2} = 1 + \mathrm{Im}(\Delta P_{\mathrm{SAW},ij})/P_{0},
\end{equation}
where $P_{0}$ is the transmitted SAW power without spin wave excitation, and $\mathrm{Im}(\Delta P_{\mathrm{SAW},ij})$ is the corresponding power absorbed by the excitation.
$\Delta P_{\mathrm{SAW}, ij}$ is given as
\begin{equation} \label{eq:Power_change}
\Delta P_{\mathrm{SAW}, ij} = \frac{\omega \mu_0 M_\mathrm{S}}{2}\int_{V_0}\left(\bm{H}_{\mathrm{d}}^{*} \cdot \delta\bm{m}\right)dV,
\end{equation}
where $\omega$ is the angular frequency of the magnetization precession, $M_\mathrm{S}$ is the saturation magnetization, $\bm{H}_{\mathrm{d}}^{*}$ is the magnetoelastic driving field and $\delta \bm{m}$ is a deviation of the normalized magnetization vector from its equilibrium due to spin wave excitation.
$V_{0}$ is the total volume of the ferromagnetic layer.
Note that Im($\Delta P_{\mathrm{SAW},ij}$) is negative because SAW energy is absorbed by spin wave excitation.

Figure~\ref{fig:dispersion}(b) shows the calculated Im($\Delta P_{\mathrm{SAW}, ij}$) for the in phase mode, which is equivalent to $|S_{ij}|^{2}$ in the experiment \cite{Weiler2011, Dreher2012}.
The calculated $|S_{ij}|^{2}$ takes a minimum at the resonance field, supporting the assumption that maximum energy transfer occurs when the spin wave eigenfrequency matches the SAW resonance frequency.
In principle, the strain tensor in the Rayleigh mode SAW is composed of $\varepsilon_{xx}$, $\varepsilon_{xz}$, and $\varepsilon_{zz}$, where the latter two components are almost negligible compared to $\varepsilon_{xx}$ in the current setup \cite{Weiler2011, Dreher2012, Kawada2025}.
The magneto-elastic driving field associated with $\varepsilon_{xx}$ takes a maximum when the relative angle between SAW propagation (along the $x$-axis) and magnetization orientation is $(45+90\beta)^\mathrm{o}$ ($\beta$: integer).
In a symmetric SAF with negligible magnetic anisotropy, the equilibrium magnetizations of the CoFeB layers at the resonance field are in a canted configuration along the axis perpendicular to the external field \cite{Ishibashi2020, Shiota2020}, accounting for the four-fold symmetry of $|S_{21(12)}|$ with respect to the magnetic field amplitude and its orientation presented in Figs.~\ref{fig:colorplot} (a) and (b).
Figures ~\ref{fig:colorplot}(c) and (d) show simulated $|S_{21(12)}|^{2}$ for different $H_\mathrm{ext}$ and $\varphi_{H}$, showing the four-fold symmetry with nonreciprocity.

\begin{figure}[t]
	\begin{minipage}{0.49\hsize}
		\includegraphics[scale=0.27]{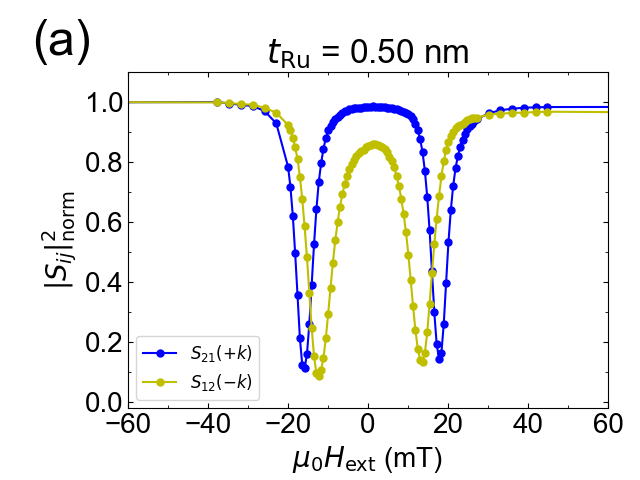}
	\end{minipage}
	\begin{minipage}{0.49\hsize}
		\includegraphics[scale=0.27]{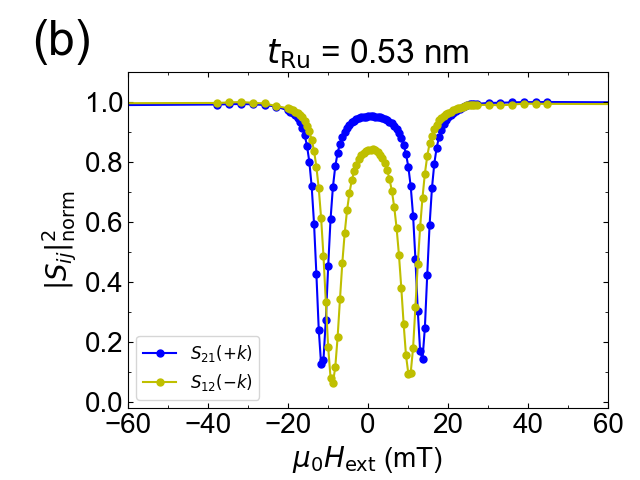}
	\end{minipage}
	
	\begin{minipage}{0.49\hsize}
		\includegraphics[scale=0.27]{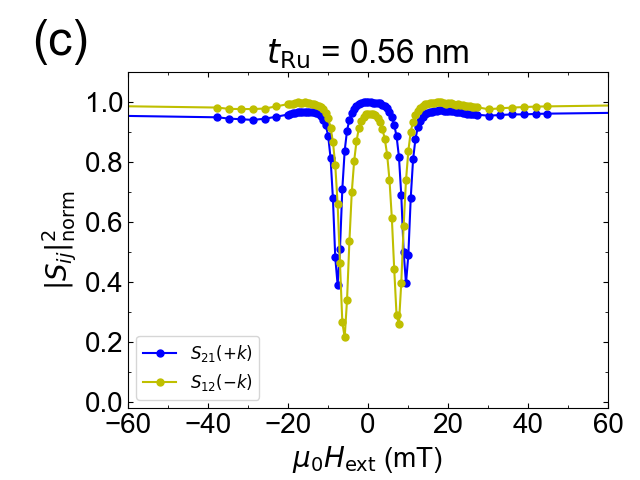}
	\end{minipage}
	\begin{minipage}{0.49\hsize}
		\includegraphics[scale=0.27]{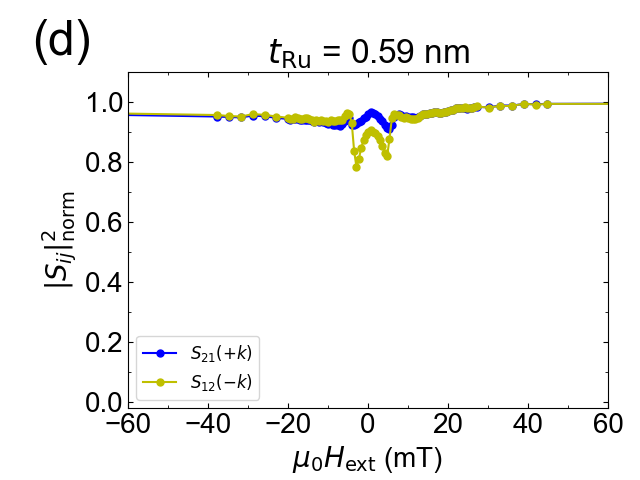}
	\end{minipage}
	\caption{$\mu_0H_\mathrm{ext}$ dependence of the normalized SAW transmission in the CoFeB/Ru/CoFeB trilayer SAF. The blue and yellow line show the results for SAW propagating in $+k$ and $-k$ directions, respectively. (a), (b), (c), and (d) show the results of the devices with $t_\mathrm{Ru}$ = 0.50, 0.53, 0.56, and 0.59 nm, corresponding to $\mu_{0}H_\mathrm{E}$ = 60.6, 39.9, 21.0, and 10.4 mT, respectively. 
		\label{fig:nonrec}
	}
\end{figure}

We take a line cut of the color plot at $\varphi_{H}$ = 45$^\mathrm{o}$ where SAW transmission significantly changes and compare the SAW propagation for $+k$ and $-k$.
The $\mu_{0}H_\mathrm{ext}$ dependence of the normalized SAW transmission $|S_{21(12)}|^2$ at $\varphi_{H}$ = 45$^\mathrm{o}$ is plotted in Fig.~\ref{fig:nonrec}(a).
The magnetic field at which the SAW transmission takes a minimum, i.e. the resonance field, differs for the two waves that travel in opposite directions.
We also find that the width of the dip at the resonance field is different for the two.
Note that the magnitude of the resonance field is the same for a given SAW propagation direction.
This is due to the magnetization process in a symmetric SAF made of FM layers with the same material and same thickness \cite{Ishibashi2020, Matsumoto2022}.
In asymmetric SAFs, the magnetization direction of the FM layers is switched by 180 degrees when the magnetic field is reversed since the layer with the larger magnetization or the smaller coercivity follows the magnetic field orientation.
The resonance field and the SAW attenuation amplitude for positive $H_\mathrm{ext}$ and negative $H_\mathrm{ext}$ are different in such asymmetric SAFs \cite{Kuess2023b}.
In contrast, in a symmetric SAF, the resonance field is symmetric with respect to the magnetic field since the magnetization is not inverted under the reversal of external field, which changes its direction only slightly.

\begin{figure}[t]
	\includegraphics[scale=0.33]{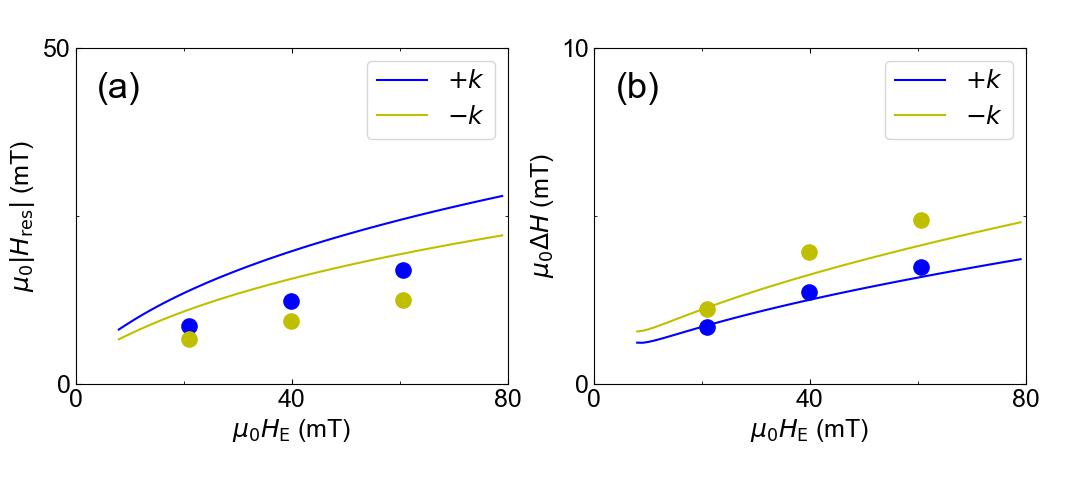}
	\caption{
	(a, b) Experimental and simulated $\mu_{0}H_\mathrm{E}$ dependences of the magnitude of the resonance field $\mu_{0}|H_\mathrm{res}|$(a) and full width at half maximum $\mu_{0}\Delta H$(b) under the external field applied along $\varphi_{H}=45^\mathrm{o}$. 
		\label{fig:HEdependence}
	}
\end{figure}

The SAW transmission spectra of the films with different thicknesses of the Ru layer are shown in Fig.~\ref{fig:nonrec}(a-d). 
Note that the interlayer exchange coupling field $H_\mathrm{E}$ decreases with increasing Ru layer thickness.
The spectra show that the absorption dip size reduces and the resonance field decreases with increasing the Ru thickness.
The dips almost vanish for the film with $t_\mathrm{Ru}$ = 0.59 nm.
We also find that the difference in the resonance field (and the linewidth of the dips) with respect to the wavenumber sign reduces as the Ru layer thickness is increased.
From the SAW transmission spectra presented in Fig.~\ref{fig:nonrec}(a-c), we extract the magnitude of the resonance field $|H_\mathrm{res}|$ and the linewidth $\Delta H$ of the corresponding absorption dip.
The dots in Figs.~\ref{fig:HEdependence}(a) and \ref{fig:HEdependence}(b) show the $\mu_{0}H_\mathrm{E}$ dependence of $\mu_{0}|H_\mathrm{res}|$ and $\mu_{0}\Delta H$, respectively.
The solid lines in Fig.~\ref{fig:HEdependence} show the numerically calculated $\mu_{0}H_\mathrm{E}$ dependence of the resonance field ($\mu_{0}H_\mathrm{res}$) and the dissipation rate ($\mu_{0}\Delta H$) at the SAW resonance frequency. 
The parameters used in the calculations are listed in Table~\ref{table1}.
We find that both $\mu_{0}|H_\mathrm{res}|$ and $\mu_{0}\Delta H$ increase with increasing $\mu_{0}H_\mathrm{E}$.
The results also show that the asymmetry in the spin wave dispersion relation causes the nonreciprocity of the SAW transmission across the SAF, and the asymmetry becomes more pronounced with increasing the interlayer exchange coupling.


In summary, we have studied the nonreciprocal propagation of surface acoustic waves (SAWs) traversing a synthetic antiferromagnet (SAF) composed of a symmetric CoFeB/Ru/CoFeB trilayer.
We measure the SAW transmission as a function of an external magnetic field and find that the resonance field and the linewidth in the SAW transmission spectra depend on the SAW propagation direction, indicating that the spin wave dispersion has an asymmetric structure induced by interlayer dipolar coupling.
Furthermore, we find the nonreciprocity increases with increasing strength of the interlayer exchange coupling, consistent with numerical calculations based on the LLG equation.
These findings show that the large nonreciprocity of SAW propagation found in synthetic antiferromagnets is caused by the asymmetry in the magnon dispersion relation, and facilitate designing suitable structures for SAW isolators and circulators.

\section*{Acknowledgment}
We are grateful to M. Ishibashi, Y. Shiota and S. Nakatsuji for fruitful discussion. This work was supported by JSPS KAKENHI (Grant Number 20J20952, 20J21915, 23KJ1159, 23KJ1419, 23H05463) from JSPS and MEXT Initiative to Establish Next-generation Novel Integrated Circuits Centers (X-NICS). H.M. acknowledges JSR Fellowship from the University of Tokyo. T. T. is supported by JSPS KAKENHI (Grant No. 24K01336)

\bibliography{ref_matsumoto}

\end{document}


\title{
Supplementary Material for\\
Exchange-tunable nonreciprocal surface acoustic waves in synthetic antiferromagnets}

\author{Hiroki Matsumoto}
\email[]{matsumoto.hiroki.7y@kyoto-u.ac.jp}
\affiliation{Department of Physics, The University of Tokyo, Hongo, Tokyo 113-0033, Japan}
\affiliation{Institute for Chemical Research, Kyoto University, Uji, Kyoto 611-0011, Japan}

\author{Tomohiro Taniguchi}
\affiliation{National Institute of Advanced Industrial Science and Technology (AIST), Research Institute for Hybrid Functional Integration, Tsukuba, Ibaraki 305-8568, Japan}

\author{Takuya~Kawada}
\affiliation{Department of Physics, The University of Tokyo, Hongo, Tokyo 113-0033, Japan}
\affiliation{Department of Basic Science, The University of Tokyo, Bunkyo, Tokyo 113-0033, Japan}

\author{Masashi Kawaguchi}
\affiliation{Department of Physics, The University of Tokyo, Hongo, Tokyo 113-0033, Japan}

\author{Masamitsu Hayashi}
\email[]{hayashi@phys.s.u-tokyo.ac.jp}
\affiliation{Department of Physics, The University of Tokyo, Hongo, Tokyo 113-0033, Japan}
\affiliation{Trans-scale quantum science institute (TSQS), The University of Tokyo, Hongo, Tokyo 113-0033, Japan}

\newif\iffigure
\figurefalse
\figuretrue

\date{\today}

\maketitle

\subsection{Dispersion relation of spin waves in a symmetric SAF}
We use the Landau-Lifshitz-Gilbert (LLG) equation \cite{Landau1935, Gilbert2004} to discuss the spin wave dispersion and magnon-phonon coupling in a trilayer SAF \cite{Dreher2012, Shiota2020}.
Two identical ferromagnetic layers with saturation magnetization of $M_\mathrm{S}$ and thickness of $t_\mathrm{FM}$, FM1 and FM2, are coupled with the strength of $J_\mathrm{ex}$.
The interlayer exchange coupling energy $J_\mathrm{ex}$ is described as
\begin{equation} \label{eq:exchange_energy}
J_\mathrm{ex} = t_\mathrm{FM}\mu_{0}H_\mathrm{E}M_\mathrm{S}.
\end{equation}
We assume the in-plane uniaxial magnetic anisotropy is negligible in the structure.
Without magnetization dynamics, free energy density $G$ is given by
\begin{equation} \label{eq:FreeEnergy_SAF}
\begin{split}
G = &-M_\mathrm{S}\mu_{0}\bm{H}_\mathrm{ext}\cdot(\bm{m}_{1}+\bm{m}_{2}) + \frac{J_\mathrm{ex}}{t_\mathrm{FM}}(\bm{m}_{1}\cdot\bm{m}_{2})\\
= &-M_\mathrm{S}\mu_{0}H_\mathrm{ext}(\mathrm{cos}(\varphi_{1} - \varphi_{H}) + \mathrm{cos}(\varphi_{2} - \varphi_{H}))\\
 &+M_\mathrm{S}\mu_{0}H_\mathrm{E}\mathrm{cos}(\varphi_{1} - \varphi_{2}).
\end{split}
\end{equation}
$\bm{m}_{1(2)}$ is the normalized magnetization vector in FM1(2).
$\bm{H}_\mathrm{ext}$ is an external field vector.
$\varphi_{1(2)}$ is the relative angle between $\bm{m}_{1(2)}$ and $+x$.
From $\partial G/\partial \varphi_{1(2)}$ = 0 and $\partial ^{2} G/\partial \varphi^{2}_{1(2)} >$ 0, we obtain the equilibrium direction of $\bm{m}_{n} (n=1,2)$ as
\begin{equation} \label{eq:varphi_i}
\varphi_{n} = (-1)^{n-1} \varphi_{0} + \varphi_{H} (n = 1,2),
\end{equation}
where
\begin{equation} \label{eq:varphi_0}
\varphi_{0} = \begin{cases}
	\pi & (H_\mathrm{ext} < - 2H_\mathrm{E})	\\			
     \mathrm{cos}^{-1}\left\lparen\frac{H_\mathrm{ext}}{2H_\mathrm{E}}\right \rparen & (|H_\mathrm{ext}| \leq 2H_\mathrm{E}) \\
					0 & (H_\mathrm{ext} > 2H_\mathrm{E})
					\end{cases}.
\end{equation}

\begin{figure}[t]
	\centering
	\includegraphics[scale=0.55]{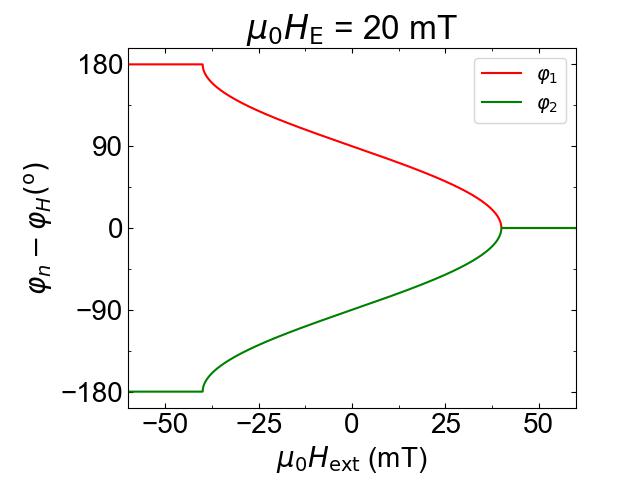}	
	\caption{The external magnetic field dependence of the equilibrium magnetization orientation simulated for $\mu_{0}H_\mathrm{E}$ = 20 mT and $\varphi_{H} = 45^\mathrm{o}$.
		\label{fig:phi}
	}
\end{figure}

Figure \ref{fig:phi} shows the $H_\mathrm{ext}$ dependence of $\varphi_{n} (n=1,2)$ when $\mu_{0}H_\mathrm{E}$ = 20 mT.
At $|\mu_{0}H_\mathrm{ext}| \leq 2H_\mathrm{E}$, the two magnetizations take a canted state due to the interlayer exchange coupling.
When the magnitude of the external magnetic field is larger than $2H_\mathrm{E}$, the magnetizations align with the magnetic field.

\begin{figure}[bt]
    \includegraphics[scale=0.35]{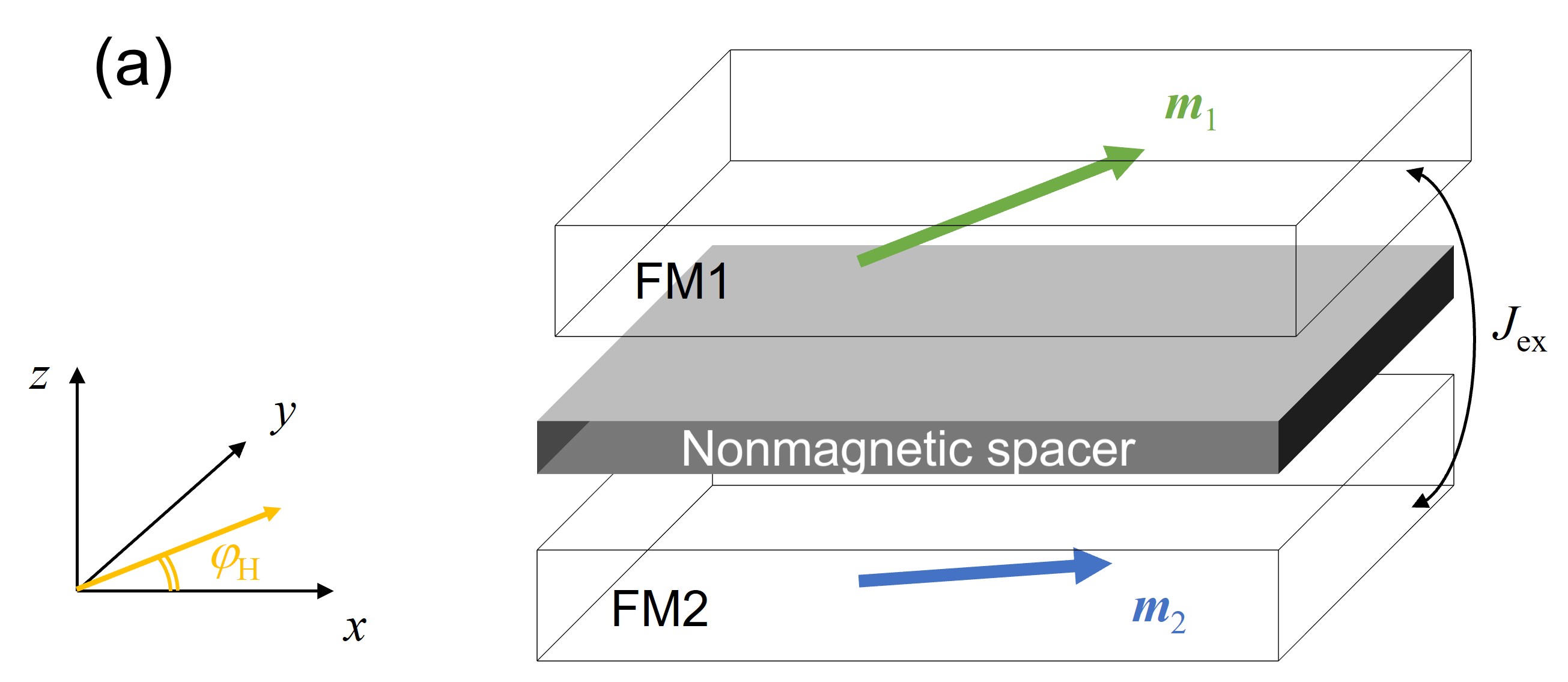}
	\includegraphics[scale=0.42]{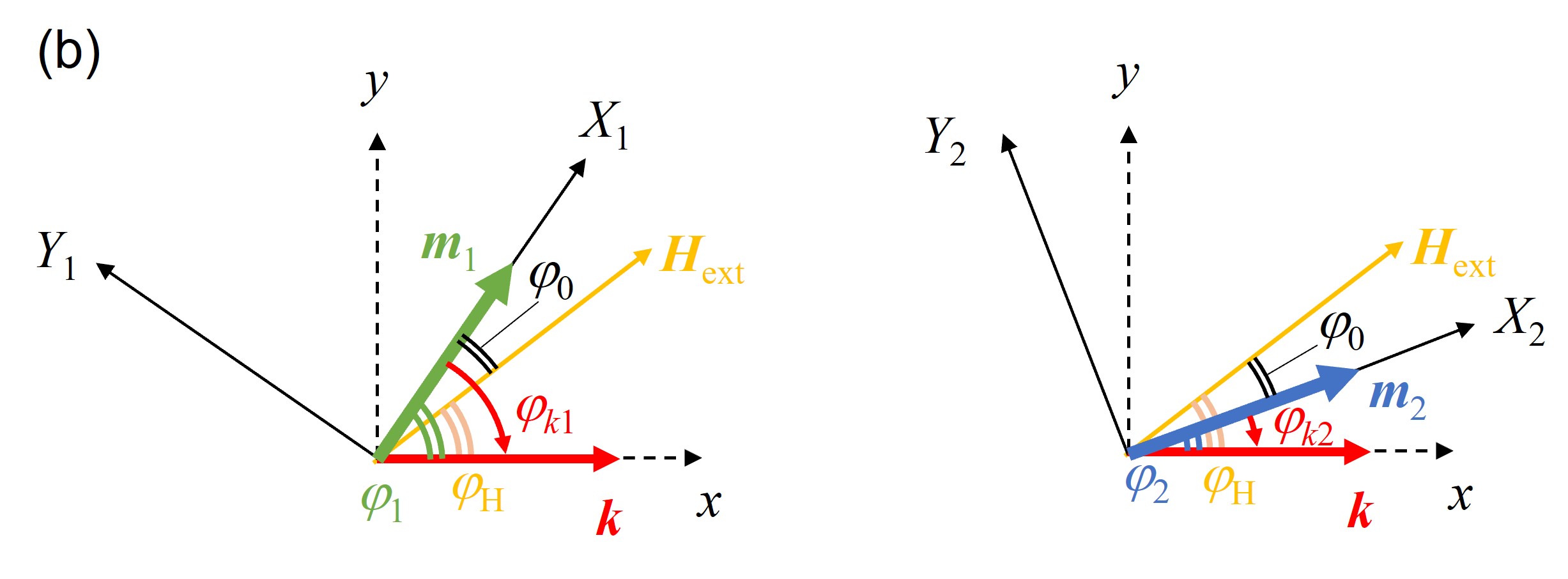}
	\caption{(a) Schematic of a trilayer SAF with the antiferromagnetic interlayer exchange coupling $J_\mathrm{ex}$. (b) Coordinate system for FM1 (left) and FM2 (right). $\varphi_0$ is defined as the relative angle between the external magnetic field $H_\mathrm{ext}$ and equilibrium normalized magnetization $\bm{m}_{1(2)}$. A spin wave is assumed to propagate along the SAW propagation direction, which is parallel to the $x$-axis. The case where the spin wave propagates in $+x$ is described in the figure. 
		\label{fig:SAF_direction}
	}
\end{figure}

The LLG equation for each ferromagnetic layer, denoted as FM$n(n=1,2)$ layer here, is given by
\begin{equation}
\frac{\partial \bm{m}_n}{\partial t} = -\gamma \bm{m}_n \times \mu_{0}\bm{H}_{\mathrm{eff}, n} + \alpha \bm{m}_n \times \frac{\partial \bm{m}_n}{\partial t},
\end{equation}
where $\gamma$ is the gyromagnetic ratio and $\alpha$ is the Gilbert damping coefficient.
The effective field vector $\bm{H}_n$ for the normalized magnetization $\bm{m}_n$ in the FM$n$ layer is described as
\begin{equation} \label{effective magnetic field}
\begin{split}
\bm{H}_n = \bm{H}_\mathrm{ext} - M_\mathrm{S}m_{nz}\bm{e}_z -H_\mathrm{E}\bm{m}_r& \\
+\bm{H}_{\mathrm{dip,}nn}+\bm{H}_{\mathrm{dip,}nr} + \bm{H}_{n}^\mathrm{d}&\\
(n,r=1,2 \; \mathrm{and} \; n \neq r)&,
\end{split}
\end{equation}
where $\bm{e}_{z}$ is normalized basis vector along $z$ axis (normal to the film plane) and $m_{nz}$ is the component of $\bm{m}_{n}$ along the $z$ axis.
The second term is the demagnetization field.
The third term represents the effective field coming from the antiferromagnetic interlayer exchange coupling.
To describe the magnetization dynamics, we introduce $X_{n}Y_{n}Z_{n}$ coordinate system as shown in Fig. \ref{fig:SAF_direction}.
We use the $X_{n}Y_{n}Z_{n}$ coordinate hereafter.
The last term is the driving microwave field described as $\bm{H}_{n}^\mathrm{d}=(H^\mathrm{d}_{nX}, H^\mathrm{d}_{nY}, H^\mathrm{d}_{nZ})^\mathrm{T}$ induced by SAW via magneto-elastic coupling.
$\bm{H}_{\mathrm{dip,}nn}$ and $\bm{H}_{\mathrm{dip,}nr}$ are the self-dipolar field and the mutual-dipolar field vectors, respectively, given by \cite{Shiota2020}
\begin{widetext}
\begin{equation} \label{eq:self_dipolar}
\bm{H}_{\mathrm{dip}, nn} = H_\mathrm{dip}
\begin{pmatrix}
-\mathrm{cos}^{2}\varphi_{kn} & -\mathrm{sin}\varphi_{kn}\mathrm{cos}\varphi_{kn} & 0 \\
-\mathrm{sin}\varphi_{kn}\mathrm{cos}\varphi_{kn} & -\mathrm{sin}^{2}\varphi_{kn} & 0 \\
0 & 0 & 1
\end{pmatrix}
\begin{pmatrix}
0 \\
m_{nY} \\
m_{nZ}
\end{pmatrix},
\end{equation}
\begin{equation} \label{eq:mutual_dipolar}
\bm{H}_{\mathrm{dip}, nr} \\ = H_\mathrm{dip}
\begin{pmatrix}
-\mathrm{cos}^{2}\varphi_{kr} & -\mathrm{sin}\varphi_{kr}\mathrm{cos}\varphi_{kr} & \mathrm{i}(-1)^{n}\mathrm{cos}\varphi_{kr} \\
-\mathrm{sin}\varphi_{kr}\mathrm{cos}\varphi_{kr} & -\mathrm{sin}^{2}\varphi_{kr} & \mathrm{i}(-1)^{n}\mathrm{sin}\varphi_{kr} \\
\mathrm{i}(-1)^{n}\mathrm{cos}\varphi_{kr} & \mathrm{i}(-1)^{n}\mathrm{sin}\varphi_{kr} & 1
\end{pmatrix}
\begin{pmatrix}
0 \\
m_{rY} \\
m_{rZ}
\end{pmatrix},
\end{equation}
\end{widetext}
where $\varphi_{kn}$ is the relative angle between spin wave propagation direction and the equilibrium directrion for $\bm{m}_{n}$ (see Fig. \ref{fig:SAF_direction}).
$H_\mathrm{dip}$ is the magnitude of dipolar field denoted as 
\begin{equation} \label{eq:dipolar_field}
H_\mathrm{dip}=M_\mathrm{S}\frac{1-e^{-2|k_\mathrm{SW}|t_\mathrm{FM}}}{4},
\end{equation}
where $k_\mathrm{SW}$ is the wavenumber of the spin wave.
We only consider the situation where the spin wave propagates along $+x$ ($-x$) and thus $\varphi_{kn}$ is described as $\varphi_{kn} = -\varphi_{n}$ ($\varphi_{kn} = \pi - \varphi_{n}$).
Therefore, (\ref{eq:self_dipolar}) and (\ref{eq:mutual_dipolar}) are written as
\begin{equation} \label{eq:self_dipolar_2}
\bm{H}_{\mathrm{dip}, nn} = H_\mathrm{dip}
\begin{pmatrix}
-\mathrm{cos}^{2}\varphi_{n} & \mathrm{sin}\varphi_{n}\mathrm{cos}\varphi_{n} & 0 \\
\mathrm{sin}\varphi_{n}\mathrm{cos}\varphi_{n} & -\mathrm{sin}^{2}\varphi_{n} & 0 \\
0 & 0 & 1
\end{pmatrix}
\begin{pmatrix}
0 \\
m_{nY} \\
m_{nZ}
\end{pmatrix},
\end{equation}
\begin{widetext}
\begin{equation} \label{eq:mutual_dipolar_2}
\bm{H}_{\mathrm{dip}, nr}(\pm k) \\ = H_\mathrm{dip}
\begin{pmatrix}
-\mathrm{cos}^{2}\varphi_{r} & \mathrm{sin}\varphi_{r}\mathrm{cos}\varphi_{r} & \pm \mathrm{i}(-1)^{n}\mathrm{cos}\varphi_{r} \\
\mathrm{sin}\varphi_{r}\mathrm{cos}\varphi_{r} & -\mathrm{sin}^{2}\varphi_{r} & \mp \mathrm{i}(-1)^{n}\mathrm{sin}\varphi_{r} \\
\pm \mathrm{i}(-1)^{n}\mathrm{cos}\varphi_{r} & \mp \mathrm{i}(-1)^{n}\mathrm{sin}\varphi_{r} & 1
\end{pmatrix}
\begin{pmatrix}
0 \\
m_{rY} \\
m_{rZ}
\end{pmatrix}.
\end{equation}
\end{widetext}

\par

Assuming $|m_{nX}| \sim 1$ and $|m_{nY}|, |m_{nZ}| \ll 1$, we define the dynamic magnetization vector $\delta \bm{m}_{n}$ and $\delta \bm{m}$ as $\delta \bm{m}_{n} = (m_{nY}, m_{nZ})^\mathrm{T}$ and $\delta \bm{m}=(\delta \bm{m}_{1}, \delta \bm{m}_{2})^\mathrm{T}$, respectively.
The LLG equation is linearized as
\begin{equation} \label{eq:linearized_LLG}
\frac{d}{dt}\delta \bm{m} = \hat{\mathbf{A}}\delta \bm{m} + \bm{T}^\mathrm{d}.
\end{equation}
The fourth order matrix $\hat{\mathbf{A}}$ is described as
\begin{equation} \label{A-matrix}
\hat{\mathbf{A}} (\pm k) = -\frac{\mu_{0}\gamma}{1+\alpha^{2}}
\begin{pmatrix}
1 & -\alpha & 0 & 0 \\
\alpha & 1 & 0 & 0 \\
0 & 0 & 1 & -\alpha \\
0 & 0 & \alpha & 1
\end{pmatrix}
\hat{\mathbf{H}}(\pm k),
\end{equation}
where $\hat{\mathbf{H}}(\pm k)$ is a matrix to describe the effective magnetic field for the dynamic magnetization when the spin wave propagates along $\pm x$ direction.
The notation of $\hat{\mathbf{H}}(\pm k)$ is given by \cite{Shiota2020}

\begin{equation} \label{eq:H_matrix}
\hat{\mathbf{H}}(\pm k) = \begin{pmatrix}
0 & H_{12} & \pm\mathrm{i}H_{13} & H_{14} \\
H_{21} & 0 & H_{23} & \pm\mathrm{i}H_{24} \\
\pm\mathrm{i}H_{24} & H_{14} & 0 & H_{12} \\
H_{23} & \pm\mathrm{i}H_{13} & H_{43} & 0
\end{pmatrix},
\end{equation}
where
\begin{equation} \label{eq:H_element}
\begin{split}
H_{12} &= H_\mathrm{ext} \mathrm{cos}\varphi_{0} - H_\mathrm{E} \mathrm{cos}2\varphi_{0} +  M_\mathrm{S} - H_\mathrm{dip}, \\
H_{13} &= - H_\mathrm{dip} \mathrm{sin}\varphi_{2}, \\
H_{14} &= H_\mathrm{E} - H_\mathrm{dip}, \\
H_{21} &= - H_\mathrm{ext}\mathrm{cos}\varphi_{0}+H_\mathrm{E} \mathrm{cos}2\varphi_{0} - H_\mathrm{dip} \mathrm{sin}^{2}\varphi_{1}, \\
H_{23} &= -H_\mathrm{E} \mathrm{cos}2\varphi_{0} - H_\mathrm{dip} \mathrm{sin}\varphi_{1}\mathrm{sin}\varphi_{2}, \\
H_{24} &= H_\mathrm{dip}\mathrm{sin}\varphi_{1}, \\
H_{43} &= -H_\mathrm{ext}\mathrm{cos}\varphi_{0} + H_\mathrm{E} \mathrm{cos}2\varphi_{0} - H_\mathrm{dip} \mathrm{sin}^{2}\varphi_{2}.
\end{split}
\end{equation}
$\bm{T}^\mathrm{d}$ is a dynamic torque from the driving field given by
\begin{equation} \label{eq:dynamic_torque}
\bm{T}^\mathrm{d} = \frac{\mu_{0}\gamma}{1+\alpha^{2}}
\begin{pmatrix}
\alpha H^\mathrm{d}_{1Y} + H^\mathrm{d}_{1Z} \\
-H^\mathrm{d}_{1Y} + \alpha H^\mathrm{d}_{1Z} \\
\alpha H^\mathrm{d}_{2Y} + H^\mathrm{d}_{2Z} \\
-H^\mathrm{d}_{2Y} + \alpha H^\mathrm{d}_{2Z}
\end{pmatrix}.
\end{equation}
The eigenvalues of $\hat{\mathbf{A}}(\pm k)$ are written as
\begin{equation} \label{eq:eigenvalue}
\lambda_{l} = - \kappa_{m,l} + \mathrm{i}\omega_{m,l},
\end{equation}
where $\kappa_{m,l} (>0)$ and $\omega_{m,l}$ are the dissipation rate and the resonance angular frequency of the $l$th $(l=1,2,3,4)$ spin wave mode in the SAF, respectively.
Two of the four eigenvalues provide the positive value of the $\omega_{m,l}$, corresponding to the in-phase and anti-phase spin wave mode.
We define the $\omega_{m,l}$s as
\begin{equation}
\omega_{m,1} > \omega_{m,2} > 0 > \omega_{m,3} > \omega_{m,4},
\end{equation}
and use $\omega_{m,1}$ and $\omega_{m,2}$ for the following discussion.
(Note that $|\omega_{m,1}|\neq|\omega_{m,4}|$ and $|\omega_{m,2}|\neq|\omega_{m,3}|$ hold with the symmetry-breaking dynamic dipolar-dipolar interaction.)

\subsection{SAW power absorption due to magnon-phonon coupling and nonreciprocal SAW transmission}
When magnetization dynamics is excited by SAW propagating along $\pm k$, power of SAW is transferred to that of spin waves, observed as the reduction of the SAW transmission in experiments \cite{Weiler2011, Dreher2012}.
The driving field $\bm{H}^\mathrm{d}$ in the experiment corresponds to the effective field originating from the magneto-elastic and magneto-rotational coupling.
For simplicity, we assume the contribution of the magneto-rotational coupling is negligible and only consider magneto-elastic coupling.
$\bm{H}^\mathrm{d}$ is calculated from the equation $\mu_{0}H^\mathrm{d}_{nY(Z)}=-\frac{1}{M_\mathrm{S}}\frac{\partial G^\mathrm{d}_n}{\partial m_{nY(Z)}}|_{\delta\bm{m}_n=0}$ using the magneto-elastic energy density $G^\mathrm{d}_n$, which is defined as
\begin{equation}
G^\mathrm{d}_n = M_\mathrm{S}b_{1,n}\Sigma_{p}\varepsilon_{pp}m_{np}^2+M_\mathrm{S}b_{2,n}\Sigma_{p \neq q}\varepsilon_{pq}m_{np}m_{nq},
\end{equation}
where
\begin{equation}
\begin{pmatrix} m_{nx} \\ m_{ny} \\ m_{nz}\end{pmatrix} = \begin{pmatrix}\mathrm{cos}\varphi_n & \mathrm{sin}\varphi_n & 0 \\ -\mathrm{sin}\varphi_n & \mathrm{cos}\varphi_n & 0 \\ 0 & 0 & 1\end{pmatrix} \begin{pmatrix} m_{nX} \\ m_{nY} \\ m_{nZ} \end{pmatrix},
\end{equation}
and $\varepsilon_{pq} (p, q=x,y,z)$ is the element of the symmetric strain tensor $\boldsymbol{\varepsilon}$.
$b_{1}$ and $b_{2}$ are the effective magnetoelastic coupling coefficient for the longitudinal and shear strain, respectively.
Here we study Rayleigh wave with components of $\varepsilon_{xx}$ and $\varepsilon_{xz}$, which is used in experiments.
The driving field $\bm{H}^\mathrm{d}$ is given by \cite{Dreher2012}
\begin{equation} \label{eq:driving_field_Rayleigh}
\mu_{0}\bm{H}^\mathrm{d} = \mu_{0} \begin{pmatrix} H^\mathrm{d}_{1Y}\\ H^\mathrm{d}_{1Z}\\ H^\mathrm{d}_{2Y}\\ H^\mathrm{d}_{2Z} \end{pmatrix} = \begin{pmatrix}
b_{1}\varepsilon_{xx}\mathrm{sin}2\varphi_1 \\
-2b_{2}\varepsilon_{xz}\mathrm{cos}\varphi_1 \\
b_{1}\varepsilon_{xx}\mathrm{sin}2\varphi_2 \\
-2b_{2}\varepsilon_{xz}\mathrm{cos}\varphi_2
\end{pmatrix}.
\end{equation}
A part of SAW energy is used for the magnetization dynamics, which results in a complex change of transmitted SAW power $\Delta P_{\mathrm{SAW}, ij}$, for $S_{ij}$, which is given by
\begin{equation} \label{eq:Power_change}
\Delta P_{\mathrm{SAW}, ij} = \frac{\omega \upmu_0 M_\mathrm{S}}{2}\int_{V_0}\left(\bm{H}^{\mathrm{d}*} \cdot \delta\bm{m}\right)dV,
\end{equation}
where $\omega$ is the angular frequency of the magnetization precession and $V_{0}$ is the total volume of the ferromagnetic layer.
The imaginary part of $\Delta P_\mathrm{SAW}$ corresponds to the amplitude change of the transmitted SAW power, which is observed as the change of $|S_{21(12)}|$ in the experiment.
Assuming $\delta \bm{m} \propto e^{-\mathrm{i}\omega t}$, $\delta \bm{m}$ is obtained by solving Eq. (\ref{eq:linearized_LLG}) as
\begin{equation} \label{eq:delta_m}
\delta \bm{m} = (-\mathrm{i}\omega - \hat{\mathbf{A}}(\pm k))^{-1}\bm{T}^\mathrm{d}.
\end{equation}
\par
Using the above formulas, the magnetic field dependence of Im($\Delta P_{\mathrm{SAW}, ij}$) is calculated.
The SAW transmission associated with magnon-phonon coupling, $|S_{ij}|^{2}$, is given by
\begin{equation} \label{simulated transmittance}
|S_{ij}|^{2} = 1 + \mathrm{Im}(\Delta P_{\mathrm{SAW}, ij})/P_{0},
\end{equation}
where $P_{0}$ is the transmitted SAW power without excitation of the spin waves. 
Magnetic energy that dynamic magnetization gains in Eq.(\ref{eq:Power_change}) is given by
\begin{equation}
    \mu_{0}\bm{H}^{\mathrm{d}*} \cdot \delta \bm{m} \approx 
    \begin{pmatrix} 2b_{1}{\varepsilon_{xx}}^{*}\mathrm{cos}2\varphi_{0}\mathrm{sin}2\varphi_{H} \\ -4b_{2}{\varepsilon_{xz}}^{*}\mathrm{cos}\varphi_{0}\mathrm{cos}\varphi_{H} \end{pmatrix} \cdot \delta\bm{m}_{1}
\end{equation}
for the in-phase spin wave mode and
\begin{equation}
    \mu_{0}\bm{H}^{\mathrm{d}*} \cdot \delta \bm{m} \approx 
    \begin{pmatrix} 2b_{1} {\varepsilon_{xx}}^{*}\mathrm{sin}2\varphi_{0}\mathrm{cos}2\varphi_{H} \\ 4b_{2}{\varepsilon_{xz}}^{*}\mathrm{sin}\varphi_{0}\mathrm{sin}\varphi_{H} \end{pmatrix} \cdot \delta\bm{m}_{1}
\end{equation}
for the anti-phase mode.
When the magnetic is applied along $\varphi_{H}$=(45+90$\beta$)$^\mathrm{o}$ ($\beta$: integer), the contribution from the longitudinal strain component $\varepsilon_{xx}$ is amplified (canceled out) for the in-phase (anti-phase) case, resulting in the remarkable (negligible) reduction of the SAW transmission, assuming that the shear strain component $\varepsilon_{xz}$ is negligible to the longitudinal strain component \cite{Dreher2012}.
As was pointed out in a previous study \cite{Asano2023}, the coupling between SAW and the in-phase spin wave mode becomes significant for antiparallel magnetization configurations under a magnetic field along $\varphi_{H}$=(45+90$\beta$)$^\mathrm{o}$, while the anti-phase counterpart dominates for the canted magnetization state ($\varphi_\mathrm{0}$=(45+90$\beta$)$^\mathrm{o}$) under a field along $\varphi_{H}$=(90$\beta$)$^\mathrm{o}$.

Besides the resonance field $H_\mathrm{res}$, we use the linewidth of the drop (full width of the half maximum) and the normalized SAW transmission at the resonance field, denoted as $\Delta H$ and $|S_{ij}|_\mathrm{norm, res}$, respectively, to characterize the simulated SAW transmission.
The imaginary and real part of $\lambda_{m,2}$ ($\omega_{m,2}$ and $\kappa_{m,2}$) represent the resonance frequency and the linewidth, respectively, which is one of the eigenvalues of $\hat{\mathbf{H}}(\pm k)$ in Eq. (\ref{eq:eigenvalue}), corresponding to the in-phase spin wave mode under a relatively low magnetic field ($|H_\mathrm{ext}|<H_\mathrm{E}$). 
The SAW power absorption described in Eq.(\ref{eq:driving_field_Rayleigh}) depends on $\varphi_{0}$ via $\hat{\mathbf{H}}(\pm k)$ and $\bm{H}^\mathrm{d}$.
$\varphi_{0}$ under the resonance field is different between the case of $+k$ and $-k$, resulting in the amplitude nonreciprocity.
(Note that the equilibrium magnetizations are in canted state at the resonance field as shown in Fig. \ref{fig:phi}.)

\subsection{Effect of shear strain for nonreciprocity} \label{subsec:shear_strain}
Nonreciprocal propagation of SAW due to the magnon-phonon coupling has been studied from the perspective of the helicity mismatch between magneto-elastic driving field and the magnetization precession \cite{Sasaki2017, Xu2020, Kuess2020, Kuess2021}.
The phase of the shear strain component $\varepsilon_{xz} (\pm k)$ of SAW (having the wavenumber of $\pm k_\mathrm{SAW}$) is shifted by 90 degrees from that of the longitudinal component $\varepsilon_{xx}(\pm k)$, expressed as
\begin{align}
    \varepsilon_{xx}(\pm k) &= \varepsilon_{xx,0} \mathrm{exp}\left\lbrace\mathrm{i}\left\lparen \pm k_\mathrm{SAW}x-\omega t\right\rparen\right\rbrace, \label{eq:varepsilon_xx}\\\    \varepsilon_{xz}(\pm k) &= \varepsilon_{xz,0} \mathrm{exp}\left\lbrace\mathrm{i}\left\lparen \pm k_\mathrm{SAW}x-\omega t \pm \frac{\pi}{2}\right\rparen \right\rbrace, \label{eq:varepsilon_xz}
\end{align}
where $\varepsilon_{xx(xz),0}$ is the amplitude of $\varepsilon_{xx(xz)}$ (positive real number, independent of the wave propagation direction).
Eqs.(\ref{eq:varepsilon_xx}) and (\ref{eq:varepsilon_xz}) mean that the Rayleigh wave has a clockwise (counter-clockwise) helicity when it propagates along $+k$ ($-k$).
For simplicity, the dissipation of SAW along the $z$-axis, which scales with the wavelength of SAW, is not included in the ansatz.
The magneto-elastic driving field shown in Eq.(\ref{eq:driving_field_Rayleigh}) is rewritten as 
\begin{equation} \label{eq:driving_field_polarity}
\mu_{0}\bm{H}^{\mathrm{d}}(\pm k) = \begin{pmatrix}
b_{1}\varepsilon_{xx,0}\mathrm{sin}2\varphi_1 \\
\mp 2\mathrm{i} b_{2}\varepsilon_{xz,0}\mathrm{cos}\varphi_1 \\
b_{1}\varepsilon_{xx,0}\mathrm{sin}2\varphi_2 \\
\mp 2\mathrm{i} b_{2}\varepsilon_{xz,0}\mathrm{cos}\varphi_2
\end{pmatrix} \mathrm{exp}\left\lbrace\mathrm{i}\left\lparen \pm k_\mathrm{SAW}x-\omega t\right\rparen\right\rbrace 
\end{equation}
indicating that the driving field is eliptically-polarized.
The helicity of the driving field depends on the wavenumber sign, which interacts with spin waves differently for oppositely propagating SAW, resulting in SAW amplitude nonreciprocity.
For the $n$th magnetization it is clockwise (counter-clockwise) when the signs of $H_{nY,0}^\mathrm{d}$ and $H_{nZ,0}^{\mathrm{d}, \pm k}$ are identical (different), which depend on the magneto-elastic coupling, magnetization orientation and the sign of the wavenumber.
When the wave propagates in the opposite direction, the polarity of the shear strain component $\varepsilon_{xz}$ changes, resulting in the reversal of the helicity of the magneto-elastic driving field.

The dynamic magnetization for a spin wave propagating along $\pm k$, $\delta \bm{m}^{\pm k}$, is given by Eq.(\ref{eq:delta_m}), which is written as
\begin{equation}
\delta \bm{m}^{\pm k} = \bar{\chi}^{\pm k}\bm{H}^{\mathrm{d},\pm k}
\end{equation}
where
\begin{equation}
\bar{\chi}^{\pm k} = \left\lparen \mathrm{i}\frac{\omega}{\mu_{0} \gamma} - \hat{\mathbf{H}}^{\pm k}\right\rparen^{-1}
\begin{pmatrix}
0 & -1 & 0 & 0 \\
1 & 0 & 0 & 0 \\
0 & 0 & 0 & -1 \\
0 & 0 & 1 & 0
\end{pmatrix}.
\end{equation}
The components of $\delta \bm{m}^{\pm k}$ are given by
\begin{align}
m_{nY}^{\pm k} &= |m_{nY}^{\pm k}|\mathrm{exp}\left\lbrace\mathrm{i}\left\lparen \pm k_\mathrm{SAW}x-\omega t + \Phi_{nY}^{\pm k} \right\rparen\right\rbrace, \label{eq:m_iY_pmk}\\
m_{nZ}^{\pm k} &= |m_{nZ}^{\pm k}|\mathrm{exp}\left\lbrace\mathrm{i}\left\lparen \pm k_\mathrm{SAW}x - \omega t + \Phi_{nZ}^{\pm k} \right\rparen\right\rbrace \label{eq:m_iZ_pmk},
\end{align}
where $\Phi_{nY(nZ)}^{\pm k}$ is phase of $m_{nY}^{\pm k}$ independent of $t$ and $x$.
Eqs.(\ref{eq:m_iY_pmk}) and (\ref{eq:m_iZ_pmk}) show that magnetization precession also has elliptic polarization, the helicity of which is clockwise (counter-clockwise) when the sign of $\mathrm{sin}\left\lparen\Phi_{nZ}^{\pm k} - \Phi_{nY}^{\pm k}\right\rparen$ is positive (negative).

\begin{figure}[h]
	\begin{minipage}{0.49\hsize}
		\includegraphics[scale=0.40]{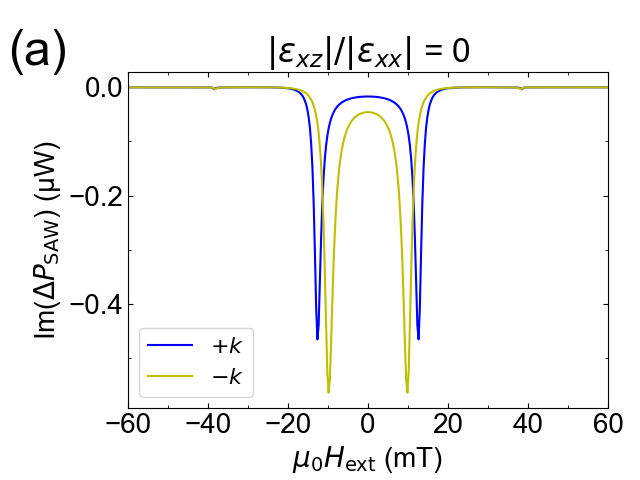}
	\end{minipage}
	\begin{minipage}{0.49\hsize}
		\includegraphics[scale=0.40]{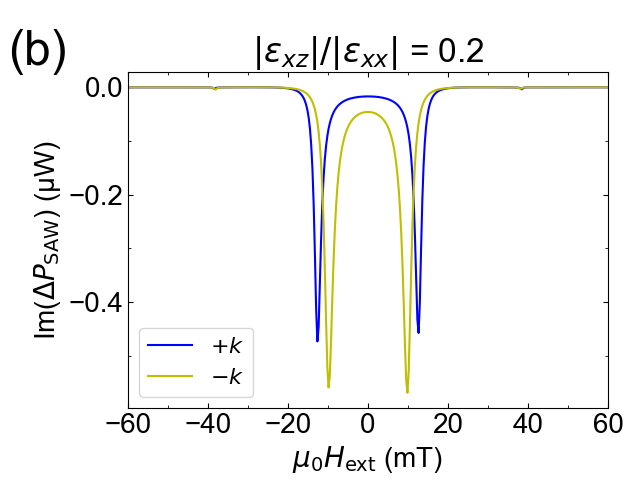}
	\end{minipage}
	
	\begin{minipage}{0.49\hsize}
		\includegraphics[scale=0.40]{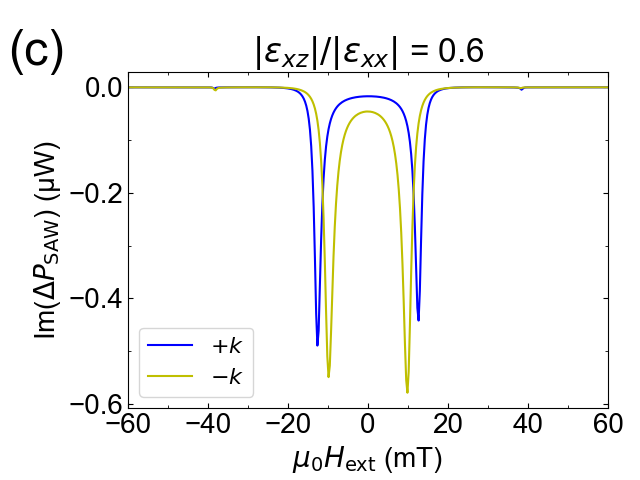}
	\end{minipage}
	\begin{minipage}{0.49\hsize}
		\includegraphics[scale=0.40]{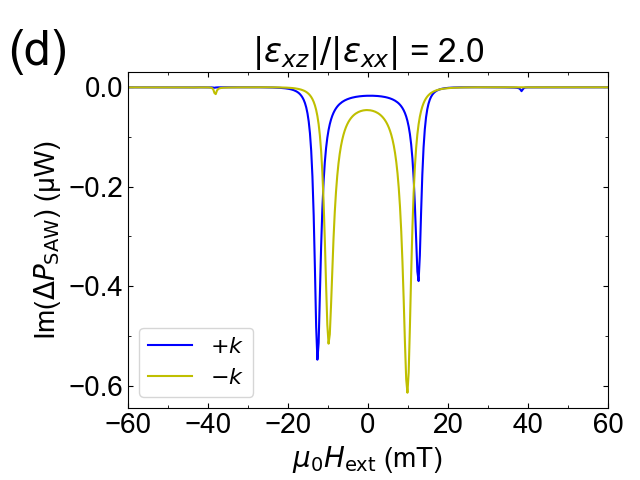}
	\end{minipage}
    \caption{The SAW power absorption dependence on the external magnetic field simulated with changing the ratio of the shear strain $\varepsilon_{xz}$ to the longitudinal strain $\varepsilon_{xx}$. 
		\label{fig:shear}
	}
\end{figure}

We carry out numerical simulations of absorbed SAW power with varying the ratio of the shear strain component to the longitudinal strain component.
Figure \ref{fig:shear} shows the external field dependence of the normalized SAW power transmission for different ratio of $\varepsilon_{xz,0}/\varepsilon_{xx,0}$.
Without shear strain, as shown in Fig. \ref{fig:shear}(a), the SAW power reduction is symmetric with respect to the external magnetic field.
The shear strain makes the curve asymmetric, which is more evident for the larger shear strain.
The driving field component along $Z$ axis, $H_{nZ}^\mathrm{d}$, shown in Eq.(\ref{eq:driving_field_Rayleigh}), is proportional to $\varepsilon_{xz}\mathrm{cos}((-1)^{n-1}\varphi_{0}+\varphi_{H})$.
This term changes its sign by reversing the magnetic field direction ($\varphi_{H} \rightarrow \varphi_{H} + \pi$), breaking the magnetic field symmetry of the SAW transmission curve.
The inversion of the wave propagation also changes the sign of $H_{nZ}^\mathrm{d}$.
Thus, as the shear strain increases, the reduction at the dip of the SAW transmission for $+k$ under the positive field and for $-k$ under the negative field become small while that for $-k$ at the negative field and for $+k$ at the positive field are enhanced.
In contrast, the resonance field and the linewidth of the SAW absorption, which are defined by spin wave dispersion, or $\hat{\mathbf{H}}(\pm k)$, are not affected by $\varepsilon_{xz,0}/\varepsilon_{xx,0}$.
One can see the nonreciprocal SAW power absorption amplitude even when the shear strain is not induced (Fig. \ref{fig:shear}(a)).
As the resonance field differs between $+k$ and $-k$, the equilibrium magnetization direction $\varphi_{n}$ and thus the magneto-elastic driving field depend on the wavenumber sign, resulting dip amplitude of SAW transmission with opposite propagation.

\clearpage
\bibliography{ref_matsumoto}